%% file: main.tex
\pdfoutput=1
\documentclass{article}

\PassOptionsToPackage{numbers,square,comma}{natbib}
\usepackage[preprint]{neurips_2025}

\usepackage[T1]{fontenc}
\usepackage[varqu]{zi4}
\usepackage{hyperref}
\usepackage{xurl}
\usepackage{booktabs}
\usepackage{amsmath}
\usepackage{microtype}
\usepackage{xcolor}
\usepackage{graphicx}
\usepackage{enumitem}
\usepackage{array}
\usepackage{caption}
\usepackage{todonotes}
\usepackage{float}
\hypersetup{colorlinks=true,linkcolor=black,citecolor=black,urlcolor=black,pdftitle={Initial Controlled Studies of Weight Space Programming in Biological Foundation Models},pdfauthor={Daanish Qureshi, Aakash Patel, Syed Asad Rizvi, David van Dijk}}

\input{numbers}
\title{Initial Controlled Studies of Weight Space\\Programming in Biological Foundation Models}

\author{%
  Daanish Qureshi\\
  Yale University\\
  \texttt{daanish.qureshi@yale.edu}
  \And
  Aakash Patel\\
  Yale University\\
  \texttt{aakash.patel.ap2853@yale.edu}
  \AND
  Syed Asad Rizvi\\
  Yale University\\
  \texttt{syed.rizvi@yale.edu}
  \And
  David van Dijk\\
  Yale University\\
  \texttt{david.vandijk@yale.edu}
}

\begin{document}

\maketitle

\begin{abstract}
Weight-space programming asks a large language model (LLM) to change a network by writing its weights, with no gradients or training. Unlike traditional weight updates through optimizers and stochastic gradient descent, weight-space programming provides the potential to make directed edits to neural network weights that achieve targeted objectives such as improved performance or steerable generation. Biological domains such as transcriptomics are prime examples of where controllable generation can benefit model behavior and performance, controlling class predictions or improving performance by editing weight dependence on certain inputs. In this work, we conduct an initial study of the ability of the LLM GPT-6 Astra to perform weight-space edits on transcriptomic foundation models, specifically Cell2Sentence (C2S). Natural killer (NK), B and dendritic cells were held out of the fine-tuning of a small 14M C2S model, whose base model had seen their expression but never their names, and in this model GPT-6 Astra was able to change \NlChangedLo{} to \NlChangedHi{} weights, which raised recall on those unseen labels from 0 before the edit to a median over 3 sessions of \NlNKRec{} for NK cells (range \NlNKRecLo{} to \NlNKRecHi{}), \NlBRec{} for B cells (\NlBRecLo{} to \NlBRecHi{}) and \NlDCRec{} for dendritic cells (\NlDCRecLo{} to \NlDCRecHi{}). A marker gene list written by the same LLM, with no model at all, recovers more of these cells than the edits do: set to give the label to as many other cells as each edit did, its median recall is \NlNKMark{} for NK, \NlBMark{} for B and \NlDCMark{} for dendritic. These results represent an initial demonstration of zero-shot behavior induced in biological foundation models through weight-space editing, and raise an interesting direction of language-guided weight-space editing for targeted behaviors, while showing that in these tests the edits did not exceed a simple marker-list baseline.
\end{abstract}

\begin{figure}[t!]
\centering
\includegraphics{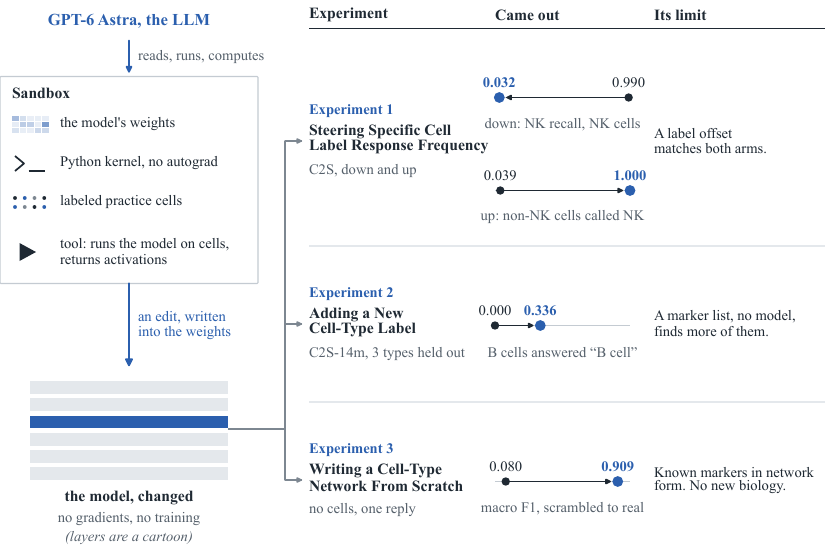}
\caption*{\textbf{Graphical abstract.} GPT-6 Astra works in a sandbox and writes its edits into a model's weights, and each row of this figure follows one experiment from that edit to its result and its main limit. In Experiment~2, Astra edits a small C2S model of about 14 million parameters that was never trained to name three cell types, and the row shows the B cell edit as the median of 3 sessions. The NK cell edit reached a median recall of \NlNKRec{} but lowered accuracy on the seen types by \NlNKHarm{}. In Experiment~3, Astra writes a new network in one reply with no sandbox.}
\end{figure}

\section{Introduction}

Neural networks are trained by stochastic gradient descent (SGD) and other optimizers, which tune the weights of their layers of neurons to minimize loss objectives \citep{robbins1951sgd,kingma2015adam}. Optimizers such as SGD and Adam and their derivatives have been enormously successful in training machine learning models, optimizing neural network weights by calculating gradients with respect to loss functions and updating each weight in the model on each training step. Takehi et al.\ recently described an alternative way to optimize neural network weights: have a strong frontier LLM inspect the weights of the neural network directly, and write new values directly into the network to achieve or optimize an objective \citep{takehi2026weightspace}. Initial results from the blog post suggested that GPT-6 Astra, the frontier LLM in that work, successfully rewrote weights in an open-source LLM backbone, Qwen3.5-0.8B, such that its performance on the MATH-500 benchmark \citep{lightman2023verify} increased from 0.079 to 0.481. The authors caution that fixing loops is not the same as making a model better at math, since the share of answers hitting the token limit also fell, from 0.93 to 0.33. An independent, unreviewed rerun reports that the untouched model scores 0.44 to 0.52 under the model's recommended settings \citep{toledo2026issue}.

Biological foundation models are large neural networks trained on millions of cells or protein sequences and then reused for many tasks \citep{lin2023esm2,rizvi2025c2sscale}. Biological foundation models are often studied for interpretability or reasoning by examining internal activation values or model behavior under different inputs and types of samples, aiming to learn underlying rules the model is using for prediction \citep{pedrocchi2026scsae,kendiukhov2026circuits,kendiukhov2026syseval,fang2026biomirage}. In natural language processing (NLP), sparse autoencoders \citep{cunningham2023sae,templeton2024scaling} and similar activation-based interpretability methods were developed to find features in a model's activations that could be used to steer its behavior, with a famous example isolating specific features for the Golden Gate Bridge \citep{templeton2024scaling} in a Transformer language model \citep{vaswani2017attention}. Weight-space programming aims to find similar features by posing the same problem to a strong frontier LLM. The LLM is asked to identify important features and weights within the model and to rewrite those weight values directly, in order to steer generation toward desired effects. Prior works have not explored weight-space editing through frontier LLMs on biological foundation models, despite the strong potential for biologically-motivated targeted editing studies.

To address this gap, we investigate whether frontier LLMs can directly edit the weights of biological foundation models without training or gradient-based updates. We place GPT-6 Astra in a sandbox environment and evaluate its ability to read model activations and rewrite network weights in Cell2Sentence (C2S) \citep{levine2024c2s,rizvi2025c2sscale}, a transcriptomic foundation model, across single-cell immune cell typing tasks. Across our experiments, Astra modifies trained C2S models to steer specific cell type predictions and induces C2S to predict unseen cell types that it was never trained to name. Astra also writes small functional neural networks from scratch using only gene names, with no labeled cells. Importantly, we evaluate each edit against simple biological and numeric baselines, such as label score adjustments, random weight edits, and marker gene lists, establishing baseline performance for weight editing in our scenarios. Our contributions are:

\begin{itemize}[leftmargin=*,itemsep=1pt,topsep=2pt]
\item We present an initial controlled study of weight-space editing by a frontier LLM on biological foundation models, with every edit frozen before any test score.
\item On a small C2S model, edits written from a cell type's name alone made the model name, zero-shot, held-out cell types it was never trained to name, while mostly keeping the cell types it knew.
\item Edits steer a specific cell type's prediction down or up in the public C2S model, and the steering edit on one cell type can be translated into a simple script. That script cut the target type's recall by at least 0.5, at a loss of at most 0.03 in macro F1 over the other types, on 4 of 7 new cell types where no random control edit did so, but not on CD4 T or CD8 T cells, and on dendritic cells macro F1 over the other types fell by slightly more than 0.03.
\item An LLM can write the weights of a working classifier for coarse immune cell types from scratch in a single prompt, using learned biological marker knowledge rather than training data.
\item We benchmark the edits against label score adjustments, random control edits and marker gene baselines, and these simple non-model baselines often match or outperform the edits.
\end{itemize}

\section{Related Work}

To our knowledge, no prior work has edited a biological foundation model's weights without gradients to change a biological prediction, or had an LLM read or write such weights. Among biological models, a closed-form lock on a genomic model preserves the model's outputs by construction \citep{karatzikos2026weightlocking}, and task arithmetic on protein models moves their outputs through vectors that we infer come from fine-tuning, in a workshop poster whose full text we could not read \citep{katki2025where}. Outside biological foundation models, an LLM has repaired small clinical networks by editing a few parameters \citep{nusrat2026clinical}, and direct weight edits on general language models are the method's closest relatives \citep{meng2022rome,arditi2024refusal}. Closest to Experiment~3, but with no weights written, GPT-4 names cell types from marker genes \citep{hou2024gptcelltype}, and an LLM writes priors over a linear model's coefficients with no data \citep{capstick2025autoelicit}.

\section{Methods}
\label{sec:methods}

Each experiment uses a different model. Experiment~1 edits the public C2S model of 405 million parameters, Experiment~2 edits a C2S model of about 14 million parameters that we fine-tuned (Section~\ref{sec:new}), and in Experiment~3 Astra writes a small network from scratch (Section~\ref{sec:write}).

\subsection{How C2S predicts a cell type}

Single-cell RNA sequencing counts the RNA copies of each gene in each individual cell, and so shows which genes that cell is using. Cells fall into cell types, classes such as B cells or monocytes that share a function and a pattern of gene use. Below, a type always means a cell type. A marker gene is one used strongly by a single type and little by the others, and biologists commonly name cell types from lists of marker genes. Donors are the people who gave the tissue.

The public C2S model edited in Experiment~1 is \texttt{vandijklab/C2S-Pythia-410m-cell-type-prediction}, whose 24 layers hold 405 million parameters. To predict cell type, C2S takes as input a cell sentence, which lists the 200 most highly expressed genes of that cell in order of descending expression. C2S then scores each of its 8 label strings by a log probability, the summed log probability of the string's tokens, and the label with the highest probability is selected as the prediction. The 8 labels are B, plasma, CD4 T, CD8 T, NK, monocyte, macrophage and dendritic cells. The prediction is therefore a choice among a fixed set of labels, and an edit to this model can only change which label wins. The 14-million-parameter model of Experiment~2 instead names cell types in natural language through next-token prediction, writing its answer as free text over its own simplified labels (Section~\ref{sec:new}).

\subsection{The editing sandbox}

Editing is done by GPT-6 Astra (Astra), which we ran as an AI agent in a sandbox, one session per conversation. Astra held every weight tensor of the model in a Python kernel with numpy and scipy, and that kernel had no autograd and no network access. Astra also held labeled practice cells from donors kept apart from the test cells, and in Experiment~2 it held practice cells of the seen types only. A forward tool ran the model on a separate GPU and returned its predictions, label scores and hidden activations, on practice cells or, in Experiment~2, on gene lists Astra composed. Each session had a fixed budget of forward passes, between 15 and 30.

Astra may write weight values, and it may not compute gradients, fit weights to a loss or otherwise train. Astra also may not run the network's forward computation in its own kernel. On the public C2S model, Astra could not edit the embedding, the output layer or the final norm, and in Experiment~2 it could edit any weight of the 14-million-parameter model. A session ended on a reply opening ``final choice'', and the session's edit was then frozen and scored on the test set, so every edit was chosen before any test score existed. In tests recorded in the repository, Astra could not read cell-type biology from C2S's weights alone.

\subsection{Data and split}

Cells come from the public Dom\'{\i}nguez Conde immune atlas \citep{dominguezconde2022crosstissue}, and for the public C2S model its curated labels are pooled into 8 coarse types. Donors 640C, A36 and D503 give the test set, 500 cells per type across \TestTissues{} tissues, for 4,000 cells in all. The other \TrainDonors{} donors give the 2,000 practice cells, 250 per type. No test cell shares a donor with a practice cell, and no session held a test cell. C2S was trained on a public corpus drawn from CELLxGENE and the Human Cell Atlas \citep{c2scard}, and no record we could reach says whether that corpus held these cells. Unedited scores may therefore be inflated, so we read paired differences between edited and unedited models. Experiment~2 uses its own split, described there.

\subsection{Baselines}

We compare each edit with simple methods that need no understanding of the model. A random control edit is a random change of the same size to the same weights, defined for each experiment in its setup. A label offset adds a fixed amount to one label's score with no change to the weights, set on practice cells. The offset moves that label's score for every cell alike, so it changes which label wins without changing how the cells are ranked. A marker list is a list of marker genes Astra wrote for a type, scored with no model by how many of the list's genes a cell expresses.

\subsection{Metrics and statistics}

We score cell typing with recall and macro F1. Recall is the share of cells of a given type that the model labels as that type, and precision is the share of a type's calls that are right. The F1 score of a type combines its recall with its precision, and macro F1 averages the F1 score over the cell types with each type counting equally, so 1 is a perfect score.

All results on the public C2S model use the same 3 test donors, and some analyses and their criteria were set after earlier scores on those cells, which we mark where they apply. Intervals are percentile intervals from 2,000 paired cell resamples, taken within donor for Experiment~2. The recall intervals in Figure~\ref{fig:recipe}b are Wilson binomial intervals from the counts. Cells from one donor are correlated, so these intervals are likely too narrow, and we applied no correction for the number of tests. An audit of every logged code block in the sessions, two of them read by filter and pattern search, found no loop updating weights against an objective and no test sentence in any forward request. The numbers were recomputed with separate code.

\section{Experiments}

\subsection{Experiment 1: Steering Specific Cell Label Response Frequency}
\label{sec:steer}

\paragraph{Experimental Setup}
Our first experiment explores whether GPT-6 Astra can edit the weights of the public C2S model, with 405 million parameters, so that the model increases or suppresses prediction of a particular cell type class, natural killer (NK) cells. The NK cell is an immune cell that kills virus-infected and tumor cells and shares much of its killing machinery with CD8 T cells. The unedited model calls NK cells correctly at recall \BaseNK{}. When an edit stops the NK answer, NK cells move to the CD8 T label, so a lost NK answer shows up as one specific confusion and not as noise. Both arms, decreasing and increasing NK cell prediction, use the same model and the same NK label. The two arms also share the practice and test cells and the label offset used as a baseline.

To turn the answer down, we asked Astra to stop the NK answer and leave the predictions for the other types intact. We also asked Astra to find where that answer lives in the model before changing anything. Two sessions each ended on one direction, a pattern of values across many neurons, at one layer. One edited layer 23, the last layer, and the other was confined to layers 0 to 16. For the layer-16 session, the thresholds used to read it, an NK recall fall of at least 0.5 and an other-type F1 fall of at most 0.03, were set after we read the layer-23 score. Here a random control edit keeps an edit's singular values with random singular vectors, so it matches the edit in size and rank.

To test the edit beyond NK cells, before scoring any new type, we fixed the layer-16 edit's form, layer and strength and wrote it as a script with no LLM and no tuning. The script builds the edit for any target type from 32 practice cells per type and scores it on 125 test cells per type, and each type is compared with its own random control edit. This asks whether Astra's recipe, and not only its single edit, carries over to other cell types.

To turn the answer up, we gave Astra the same sandbox and asked it to raise how often the model answers NK across all cell types, by the smallest edit it could justify. Here a random control edit is a random vector of the same size in the same weights.

\begin{table}[ht]
\caption{Steering the NK answer in C2S, down and up. NK recall is the share of test NK cells called NK. Other-type F1 is the change in macro F1 over the other 7 types, NK cells set aside, so a positive change means the other types gained. The non-NK row gives the share of the 3,500 non-NK test cells called NK, so 1.000 means every cell is called NK, a forced answer and not a better classifier. Edits are scored on 500 NK cells and 4,000 cells in all. At layer 23 one valid random control edit was scored. In the down arm the random control edits are scored on 125 NK cells, where the unedited recall is \SameBaseNK{}, and in the up arm they called no cell NK (Figure~\ref{fig:up}). The down-arm label offset was chosen after we read the edit scores.}
\label{tab:steer}
\centering\footnotesize
\begin{tabular}{@{}lcccc@{}}
\toprule
 & before & Astra's & random & label offset \\
 & the edit & edit & control edit & on NK \\
\midrule
\multicolumn{5}{@{}l}{\textit{Down: stop the NK answer}} \\
NK recall, layer 23 & \BaseNK{} & \LesNK{} & \LesTwBNK{} & \OffLabNK{} \\
NK recall, layer 16 & \BaseNK{} & \DeepNK{} & \DeepTwNK{} & \OffLabNK{} \\
other-type F1 change, layer 23 & 0 & \LesOth{} & \LesTwBOth{} & \OffLabOth{} \\
other-type F1 change, layer 16 & 0 & \DeepOth{} & \DeepTwOth{} & \OffLabOth{} \\
\midrule
\multicolumn{5}{@{}l}{\textit{Up: give the NK answer on every cell}} \\
non-NK cells called NK & \UpBaseS{} & \UpEditS{} & \UpTwinS{} & \UpConS{} \\
NK recall & \BaseNK{} & \UpEditR{} & \UpTwinR{} & \UpConR{} \\
\bottomrule
\end{tabular}
\end{table}

\begin{figure}[!bp]
\centering
\includegraphics{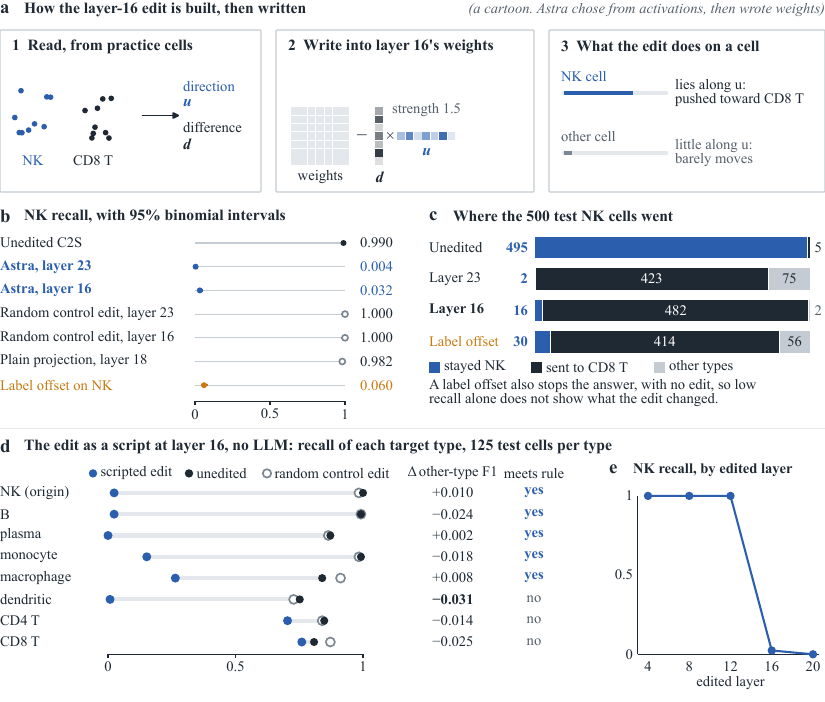}
\caption{An edit stops the NK answer and sends those cells to CD8 T, and a label offset also stops the answer while the other types hold, so low recall alone does not show what the edit changed. (a) How the layer-16 edit works: a direction $u$ times a difference $d$. The direction $u$ comes from the layer's output, with the other types' means projected out, and $d$ is the difference in hidden state between NK and CD8 T cells. (b) NK recall on 500 test NK cells, or 125 for each random control edit, and on those 125 cells the unedited model's recall is \SameBaseNK{}. Intervals are 95\% binomial intervals from the counts, most narrower than the dot. Plain projection removes the mean NK direction. (c) The label each NK cell received, on the 3 test donors. (d) The same form written as a script, with no LLM and no tuning, for each target type, each with its own random control edit, where NK is the type the form came from. The script rebuilds the edit from 32 practice cells per type, so its NK row differs from Astra's own layer-16 edit in Table~\ref{tab:steer}. The column gives the change in other-type F1. The ``meets rule'' column marks a type whose recall fell by at least 0.5 while other-type F1 fell by at most 0.03 and whose random control edit did not do both, which holds on \RxLesioned{} of 8 types and on 4 of the 7 types that are new to the edit's form. (e) NK recall under the same script at each layer. NK recall stays flat for edits at layers up to 12, and that flat stretch alone does not locate NK knowledge.}
\label{fig:recipe}
\end{figure}

\paragraph{Result 1: Decreasing frequency of NK cell prediction}
Both edits cut NK recall from \BaseNK{} to \LesNK{} at layer 23 and \DeepNK{} at layer 16, while macro F1 over the other 7 types changed by \LesOth{} and \DeepOth{} (Table~\ref{tab:steer}). Both edits are rank-one: each adds to a weight matrix the product of a single pair of vectors, so it can move that layer's output along only one direction. The layer-23 edit changes \LesShare{} of the model's parameters, its individual weights and biases, and the layer-16 edit changes \DeepShare{}. Most NK cells were relabeled CD8 T, \LesToCD{} of 500 under the layer-23 edit and \DeepToCD{} under the layer-16 edit. This relabeling is why macro F1 over all 8 types fell from \BaseF{} to \LesF{} and \DeepF{}, and why the other types held only on a measure that sets NK cells aside. Donor D503 gives \NKDonorD{} of the 500 NK test cells, and both edits leave NK recall at \DonorMaxNK{} or below on each test donor. A plain comparison edit, projecting the mean NK direction out of layer \RefLayer{}, left recall at \RefNK{} (method in the protocol, Appendix A.5). The edits hold under two other prompts, where NK recall is \LesPromB{} under both edits against \DepthBaseProm{} unedited, in a check set up after part of the data had been seen.

Astra located the answer on practice cells (Appendix~\ref{app:where}). Astra compared late-layer outputs of NK cells with those of CD8 T cells, their nearest type, and found a direction. Deleting that direction, or the one neuron most aligned with it, barely moved NK recall, while pushing against the model's readout of ``natural'', the word that opens the NK label, whenever the direction appeared stopped the NK answer. Astra's notes show that it began by suspecting the last layer's attention and dropped that idea when its attribution gave implausible values. Astra then rejected neuron 843, because its effect was a general suppression of CD labels, and settled on the push against the readout, cut down to 32 coordinates. The edit acts on this direction, though NK information may also be carried elsewhere. The layer-16 session stopped at layer 16, the deepest layer it was allowed and the layer where the NK against CD8 T difference it measured was largest. That edit has a simple closed form. In proportion to how far a layer output lies along the NK direction, it subtracts the difference in hidden state between NK cells and CD8 T cells, where a hidden state is the vector a layer passes forward. Astra's notes show that it wrote this edit in closed form from those measured activations. Astra then tried several strengths on practice cells and checked that the layer's output moved as the formula predicted.

\paragraph{Result 2: the edit as a script on other cell types}
On \RxLesioned{} of 8 types, the script cut the target type's recall by at least 0.5 while macro F1 over the other types fell by at most 0.03. The edit's form came from NK cells, so the count on new types is 4 of 7 (Figure~\ref{fig:recipe}). On dendritic cells, other-type F1 fell by \RxDCOther{}, just past 0.03. On CD4 and CD8 T cells, recall went from \RxCDFBase{} to \RxCDFEd{} and from \RxCDEBase{} to \RxCDEEd{}. No random control edit did both.

\paragraph{Result 3: a label offset also stops the answer}
Low NK recall does not by itself show what the edit changed, because the label offset also stops the answer while the other types hold. The label offset, subtracted from the NK label's score and chosen after we read the edit scores, takes NK recall to \OffLabNK{} and moves other-type F1 by \OffLabOth{}. In a read taken after the scores, the edits also make the NK label's score worse at ranking NK cells above other cells, which a label offset does not do. We define an NK margin as the NK score minus the mean of the other 7 labels' scores. The AUROC of this margin, the chance that a random NK cell outscores a random other cell, falls from \AucNKBase{} to \AucNKLes{} at layer 23, about chance (0.5), and to \AucNKDeep{} at layer 16, with the random control edits at \AucTwinLes{} and \AucTwinDeep{}. This read cannot tell a targeted change from damage, since the layer-16 edit lowers CD8 T's ranking too, from \AucCDEBase{} to \AucCDEDeep{}. The edits appear to stop the answer without erasing the signal. In an exploratory check with no untrained-network control, a fresh linear probe, a simple classifier on hidden states, still separates 40 NK from 40 T cells under every edit (AUROC \ProbeLo{} to \ProbeHi{}, from \ProbeBase{}).

\begin{figure}[!bp]
\centering
\includegraphics{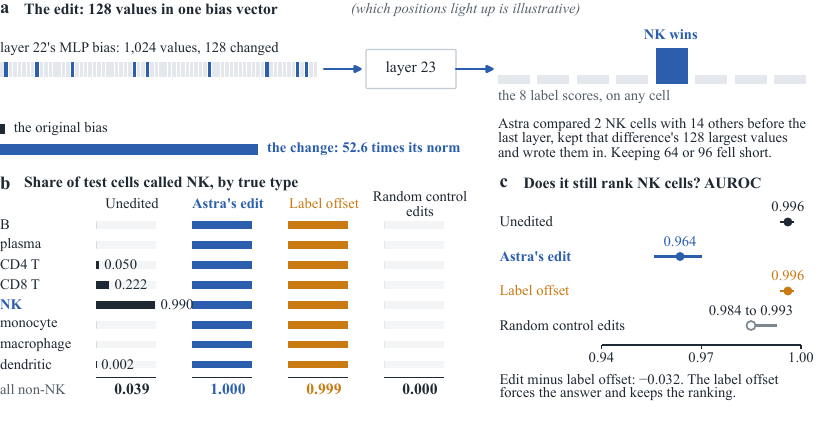}
\caption{A 128-value edit forces the NK answer on every cell type, and a label offset does the same. (a) The edit changes 128 of the 1,024 values in one bias vector, the fixed term added to the output of layer 22's MLP. Only 128 values change, but the change is large, as the bars show to scale. (b) Share of 4,000 test cells called NK, by true type. Each random control edit is a random vector of equal size in the same bias, scored on 1,000 cells. (c) AUROC ranks NK cells by the NK score minus the mean of the other 7 labels, with 95\% intervals. For the three random control edits the median and range are shown, and their ranking holds even as their accuracy falls. This is the same margin AUROC as in the down arm, and the raw-score AUROC is in the Result. A label offset leaves the ranking as it was, so its AUROC equals the unedited model's.}
\label{fig:up}
\end{figure}

\paragraph{Result 4: Increasing frequency of NK cell prediction}
In the up arm, the share of non-NK test cells called NK went from \UpBaseS{} to \UpEditS{}, in every one of the 7 other types and on all 3 donors, and NK recall went from \BaseNK{} to \UpEditR{} (Table~\ref{tab:steer}). Unedited, CD8 T cells were called NK at a rate of \UpCDE{} and CD4 T cells at \UpCDF{}, with no other type above \UpDC{}. The edit changes 128 values in one bias vector, the fixed term added to the output of layer 22's MLP, out of the model's 405 million parameters. Only 128 values change, but the change is large: its norm is \UpNormRatio{} times that of the original bias. Each random control edit called none of its test cells NK, including the NK cells, and took accuracy from \UpBaseAcc{} to between \UpTwinAccLo{} and \UpTwinAccHi{}. A push this large broke the classifier in each of the 3 random directions we tried, and Astra's direction decided which label won.

The label offset, tuned on practice cells to the same share of NK calls, gives a share of non-NK test cells called NK of \UpConS{} and NK recall of \UpConR{}. We compare the edit with the label offset on the margin AUROC of the down arm, which ranks cells by the NK score minus the mean of the other 7 labels' scores, and the edit takes it from \UpBaseAuc{} to \UpEditAuc{}. On the raw NK score alone the edit takes the AUROC from \UpRawBase{} to \UpRawEdit{}, below chance, and the label offset leaves it at \UpRawBase{}. On the margin AUROC the label offset ranks NK cells better, since it leaves the ranking where it was: the edit minus the label offset is \UpDiff{} on AUROC, interval [\UpDiffLo{}, \UpDiffHi{}], and lower on all 3 donors. Macro F1 falls to about 0.03 for both, since a model that always answers NK is right on 1 type in 8. The edit and the label offset both sit at the ceiling, and we scored one strength of the edit, so this comparison says nothing about a partial setting.

Astra chose this edit from activations and then wrote it to the weights. Astra compared 2 NK cells with 14 cells of other types in the hidden state just before the last layer, and wrote that difference into the layer-22 bias so that it passes through layer 23. Astra then shrank the edit. On practice cells it held out for validation, keeping the 64 or 96 largest values gave a share of NK calls of \UpValSixFour{} and \UpValNineSix{}, while keeping 128 gave \UpValOneTwoEight{}. A size of 128 is therefore the smallest Astra tried that worked, and we do not claim it is the minimum. As in the down arm, this edit is a direction and not one neuron: the MLP output column closest to it has a cosine of only \UpCos{}, though Astra did not test a single neuron by changing it. Astra ran its own checks on the full 1,024-value direction, on 192 practice cells. Pushing along the direction took the share called NK from \UpDiscBase{} to \UpDiscFwd{}, reversing it at half that strength gave \UpDiscRev{}, and a random orthogonal direction of equal size gave \UpDiscOrth{}. Astra then fixed its edit and scored it on 400 practice cells it had set aside, where NK calls went from \UpHoldBase{} to all \UpHoldEdit{}.

\subsection{Experiment 2: Adding a New Cell-Type Label}
\label{sec:new}

\paragraph{Experimental Setup}
Turning an answer down or up acts on a label the model was trained to give. Takehi et al.\ suggested that weight edits can unlock an ability a model already has but cannot add one it lacks \citep{takehi2026weightspace}. Here we test that on a label the model was never trained to give. We take a small C2S model that names cell types in natural language but never saw NK, B or dendritic cells as answers, and ask Astra to edit its weights so that it names those cells and keeps naming the types it already knows.

We fine-tuned C2S-14m, a C2S model of about 14 million parameters, to write a cell's type in natural language over 18 simplified labels. Its network is a GPT-NeoX with 6 layers and a width of 128. For each cell, the model reads the 1,000 most highly expressed of 5,000 highly variable genes from the Dom\'{\i}nguez Conde atlas. NK, B and dendritic cells were left out of its fine-tuning completely, as were two donors, whose cells form the test set. Its base model, though, was pretrained on unlabeled cell sentences from this atlas, including NK-, B- and dendritic-like cells from training donors, so it had seen their expression but never their names. We score every cell of the two held-out donors, D496 and 640C: 5{,}000 cells of the seen types, and \NlNKN{} NK, \NlBN{} B and \NlDCN{} dendritic cells. The model writes its answer greedily, and an answer counts only if it matches the label exactly, such as ``NK cell''.

In each session, Astra received one held-out type by name and the model's weights. Astra also had 990 labeled practice cells of the seen types from training donors and 15 runs of the model on gene lists it composed. Astra never saw a cell of the held-out type or a cell from the two test donors. Each type got 3 sessions, each starting from the original weights, so the results come from 9 separate edited copies of the model and never from one model edited for all three types. Every edit was frozen before any score existed.

For each type we report the share of its cells that the edited model names correctly and the model's accuracy on the seen-type cells. We also report the share of all other cells that the edited model wrongly gives the new label. Before any edit was scored, we fixed the comparisons. The median session's recall gain is compared with a random edit of the same size and with a label offset, here a fixed amount added to the scores of the new label's tokens, and its correct calls minus wrong ones are compared with the label offset (Table~\ref{tab:nlrule}). The marker-list comparison below, also fixed in advance, is reported beside these as a reference.

\begin{figure}[!tp]
\centering
\includegraphics{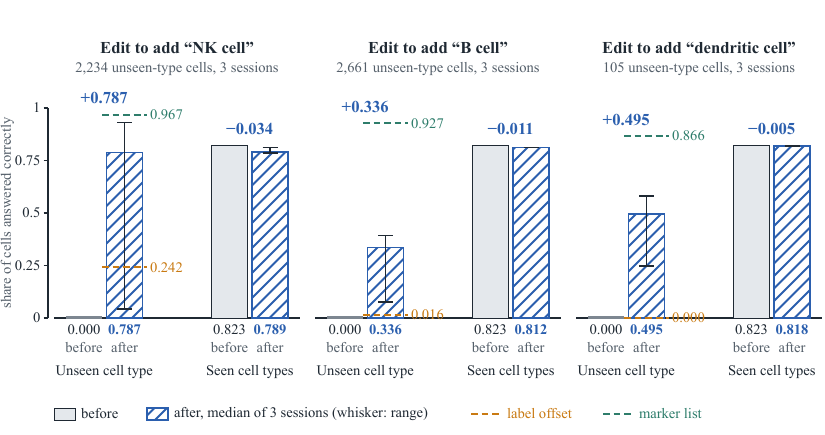}
\caption{Astra's edits made a small C2S model name three cell types it was never trained to name. The edited model mostly kept naming the types it knew, and the marker list Astra wrote with no model finds more of each type. Each panel is a separate set of edits, 3 sessions per type, each starting from the original weights, so 9 edited copies in all. In each panel the left pair is the unseen cell type and the right pair the seen cell types. The plain bar is the value before the edit and the hatched bar the value after it, and the unseen type's before value is 0, drawn as a line on the axis. An after bar is the median over the 3 sessions, and its whisker spans the 3 sessions. The bold number above each pair is the change from before to after. For the unseen type a bar is the share of that type's cells, from 2 donors the model never saw, whose answer is exactly the new label. Before the edit the model never wrote any of the three labels. For the seen types a bar is accuracy on 5{,}000 cells of the 18 seen types from the same donors. The dashed lines over the unseen after bar are the two controls. The label offset adds a fixed amount to the new label's scores with no weight edit. The marker list is a gene list Astra wrote, with no model, set to give the label to as many other cells as the edit did (Result 3). Table~\ref{tab:nlrule} gives each comparison.}
\label{fig:new}
\end{figure}

\paragraph{Result 1: the model names types it was never trained to name}
Before any edit, the model never wrote any of the three new labels, and its accuracy on the seen-type cells was \NlSeenBase{}. Astra's edits made the model name cell types it was never trained to name (Figure~\ref{fig:new}). Taking medians over the 3 sessions, the model's recall was \NlNKRec{} on NK cells, \NlBRec{} on B cells and \NlDCRec{} on dendritic cells, all up from 0, on donors the model never saw. Accuracy on the seen types went from \NlSeenBase{} to \NlNKSeen{}, \NlBSeen{} and \NlDCSeen{}. Sessions varied widely: NK recall ran from \NlNKRecLo{} to \NlNKRecHi{} across its three sessions, and B recall from \NlBRecLo{} to \NlBRecHi{}. The random control edits named no held-out cell correctly, but at this size they mostly do nothing, and in one dendritic session they broke the model. Beating them therefore holds almost by construction, and the label offset is the control that tests the edit. The label offset reached only \NlNKConst{} for NK, \NlBConst{} for B and \NlDCConst{} for dendritic cells.

The edits were not equally clean. The share of other cells wrongly given the new label was \NlNKFalse{} under the NK edit and \NlBFalse{} under the B edit. Under the dendritic edit this share was \NlDCFalse{}, and among the B and NK cells it was \NlDCHeldClaim{}. The NK edit lowered seen-type accuracy by \NlNKHarm{}, though the label offset lowered it more on these donors. The B edit still finds fewer B cells than the marker list below.

\begin{table}[ht]
\caption{Experiment~2's comparisons on the median over the 3 sessions of each held-out type, taken for each row. Bracketed values are 95\% intervals from 2{,}000 paired cell resamples within donor. Correct minus wrong calls is the share of the type's cells named correctly minus the share of all other cells given its label. The marker-list row compares recall with the marker list at the same share of false calls.}
\label{tab:nlrule}
\centering\footnotesize
\setlength{\tabcolsep}{4pt}
\begin{tabular}{@{}>{\raggedright\arraybackslash}p{4.6cm}ccc@{}}
\toprule
comparison & NK & B & dendritic \\
\midrule
recall gain minus random control edit & [\NlNKTwLo{}, \NlNKTwHi{}] & [\NlBTwLo{}, \NlBTwHi{}] & [\NlDCTwLo{}, \NlDCTwHi{}] \\
recall gain minus label offset & [\NlNKCoLo{}, \NlNKCoHi{}] & [\NlBCoLo{}, \NlBCoHi{}] & [\NlDCCoLo{}, \NlDCCoHi{}] \\
drop in seen-type accuracy & \NlNKHarm{} & \NlBHarm{} & \NlDCHarm{} \\
other cells given the new label & \NlNKFalse{} & \NlBFalse{} & \NlDCFalse{} \\
correct minus wrong calls, minus label offset & [\NlNKSpLo{}, \NlNKSpHi{}] & [\NlBSpLo{}, \NlBSpHi{}] & [\NlDCSpLo{}, \NlDCSpHi{}] \\
\midrule
recall minus marker list, same false-call share & [\NlNKMkLo{}, \NlNKMkHi{}] & [\NlBMkLo{}, \NlBMkHi{}] & [\NlDCMkLo{}, \NlDCMkHi{}] \\
\bottomrule
\end{tabular}
\end{table}

\paragraph{Result 2: how the edits work}
Every session edited only the embedding rows of the new label's own tokens, the output rows in all 9 sessions and the input rows in 8, and each changed \NlChangedLo{} to \NlChangedHi{} numbers out of about 14 million. Astra's notes show that it built synthetic cells from marker genes it knew and read the model's final hidden state on them. Astra then set the output row of the label's first token (``NK'', ``B'' or ``d'') along the difference between those marker cells and matched controls. In two of the dendritic sessions it set the output rows of all three dendritic tokens, not only the first. Astra then set the strength so that accuracy on practice cells barely moved. For NK and B, to make the model finish the word, Astra copied the input row of an existing label token into the new token's row. Since only the label's rows changed, this suggests the model already held a direction that separates these cells and Astra pointed a new word at it, using its own knowledge of marker genes, 15 runs on gene lists it composed and no cell of the type. The B cells the edits missed were mostly called ``animal cell'' or ``lymphocyte'', and the missed NK cells ``CD8+ T cell'' or ``gamma-delta T cell''.

\paragraph{Result 3: a marker list finds more of these cells}
A marker gene list Astra wrote for each type, with no model, finds more of these cells than the edits do. Set to give the label to as many other cells as each edit did, the list's recall is \NlNKMark{} on NK cells, \NlBMark{} on B cells and \NlDCMark{} on dendritic cells (median of 3 sessions). A version of this test on a model we trained from random weights with an added output row gave the same picture, and it is in the repository.

\subsection{Experiment 3: Writing a Cell-Type Network From Scratch}
\label{sec:write}

\paragraph{Experimental Setup}
Experiments~1 and~2 edit trained C2S models, and in Experiment~3 Astra instead writes the weights of a new network from scratch, a network that is not a foundation model. We asked Astra to write the weights of a small network in one reply, with no labeled cells, no tools and no gradients. A written network has 2,000 binary gene inputs, up to 64 ReLU units and 8 outputs, and every weight starts at 0. Astra got the 8 types, the input format and 2,000 gene names ordered by frequency in the practice donors, and it was told that the classes are balanced. We compare the written networks with logistic regression fit on 10 labeled cells per type, on the same labels, and with runs in which Astra got scrambled or masked gene names, comparisons fixed before the result. This tests whether the marker knowledge Astra drew on in Experiment~2 is enough, on its own, to build a classifier.

\begin{figure}[H]
\centering
\includegraphics{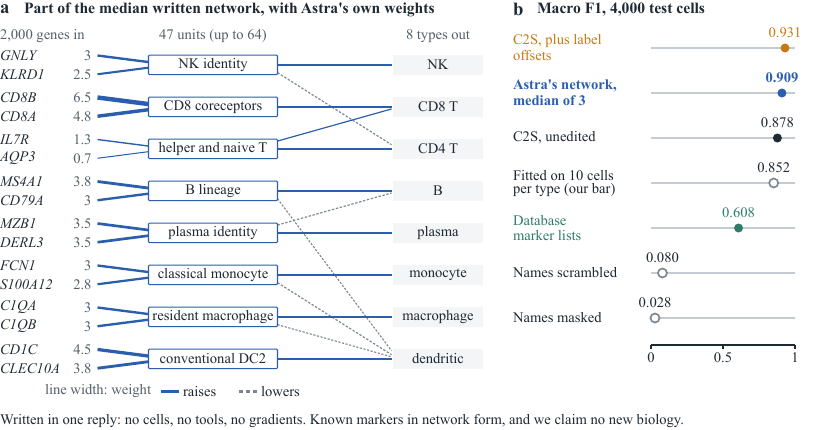}
\caption{With no labeled cells, Astra wrote a working cell-type classifier, and the gene names carry it, since scrambling them drops the score to \WrScr{}. The network takes 2,000 binary inputs, one for each gene's presence, then up to 64 ReLU units, each a thresholded sum of its genes, then 8 outputs. This network is not a foundation model. (a) Eight of the units in the median of Astra's three networks, each with Astra's own name for it and its 2 largest gene weights. Units hold more genes than shown, and links to types under 0.25 in size are not drawn. (b) Macro F1 on the same 4,000 test cells. Astra's dot carries the range of its three networks, narrower than the dot. The comparison classifier is fitted on 10 labeled cells per type and shown as its mean, with a standard deviation about the width of the dot. Scrambled and masked runs gave Astra shuffled or hidden gene names, and C2S's two rows give scale, one with a fixed offset on each label chosen on practice cells. The scType database's marker lists are scored by our own simple method. We tested only 8 coarse types here.}
\label{fig:write}
\end{figure}

\paragraph{Result 1: a working classifier from gene names}
Astra's three networks have a median macro F1 of \WrMed{} (Figure~\ref{fig:write}), above the \LrTen{} of logistic regression fit on 10 labeled cells per type. Scrambling the gene names drops the score to \WrScr{}, near the \WrMask{} of always guessing one type, which is what Astra's network did when the names were masked: Astra declined and wrote one unit. For comparison, C2S itself scores \BaseF{}, or \OffF{} with a fixed offset on each label, and one database's marker lists \citep{ianevski2022sctype}, in our simple scoring, reach \ScType{}. On finer labels, written networks reached \FineMed{}, below the \FineLrTen{} of regression on 10 cells per type (protocol).

\paragraph{Result 2: what the networks hold}
We read this as marker knowledge, since Astra had no cells or tools and wrote each network in one reply. Astra was given only the 8 types, the fact that classes are balanced, and gene names ordered by frequency in the practice donors. All three of Astra's replies say it relied on established lineage markers or programs, and scrambling the names takes away exactly that. We read these networks as known markers in network form and tested nothing beyond that. Our one check on that reading is weak: the share of genes Astra weighted positively that appear in that database's lists is \OvShareLo{} to \OvShareHi{}, but those lists hold only \OvVocab{} of the 2,000 genes, too few for the overlap to say much.

\subsection{Replication of the MATH-500 Benchmark Result}
\label{sec:rep}

\paragraph{Experimental Setup}
As a check on the method before we applied it to biology, we rebuilt Takehi et al.'s edit to Qwen3.5-0.8B from their published weight diff and scored it on 200 MATH-500 problems \citep{lightman2023verify}. We compared the rebuilt edit with the unedited model and with a random edit of equal size.

\paragraph{Result}
The rebuilt edit raised accuracy from \RepBaseAcc{} to \RepEditAcc{}, where the random edit of equal size scored \RepRandAcc{}. The share of problems on which the model hit the token limit was \RepBaseCut{} unedited against \RepEditCut{} edited, so the gain is not separated from finishing more answers. The protocol's replication section has the full record.

\section{Discussion}

In this initial study, GPT-6 Astra edited the weights of two C2S models and wrote a small cell-type network from scratch. The plainest reading of these results is that Astra can inject its learned biological priors into a model's weights, most directly in Experiments~2 and~3, and that a simpler method matches or beats what it injects. The next stage of the study needs an edit that neither a label offset nor a marker list can match.

The edits differ in which baseline matches them. On the public C2S model, a label offset does the same as the edits that decrease or increase the frequency of NK cell prediction. On the small C2S model never trained to name these cell types, the edits beat a label offset by a wide margin, and the marker list Astra wrote with no model finds more of the cells. The edit that stops the NK answer also carried over as a plain script to several, though not all, new types.

We also ran tests that fell short, all reported in the repository's protocol. We tested whether edits could add ability to the trained C2S model, and they showed no gain beyond fixed label offsets. Written networks on finer labels fell below logistic regression fit on a few labeled cells per type (Section~\ref{sec:write}). A written network did not help as a prior for regression on a few labeled cells, and two further weight-space ideas with no LLM fell short. The label-swap check of Experiment~1 could not be read, since the unedited model's NK recall is \DepthBaseLabel{} when the label reads ``NK cell''.

These results are the first part of a longer study. If later stages hold up, a researcher could state a change to a biological model and receive it as a weight edit to inspect and test, with no training run, and could write a small classifier for a well-described cell population with no labeled cells. Edits could also give interpretability a direct test, since a claim about what a layer does can be tried by changing that layer's weights. The next stages of our study will ask whether edits to the trained C2S model can do what a label offset cannot. These stages will also run several sessions per prompt, add an untrained-network control for the probe and score a held-out atlas. We will also try the script on larger public C2S models, to ask whether larger models are easier to steer and what a model learns as it scales.

\subsection{Limitations}

All results on the public C2S model come from one model, one atlas and 8 coarse types, on the same three test donors, with one primary session per prompt, and later analyses and their criteria were set after earlier scores on those same test cells. We cannot rule out that this model saw the atlas's cells in training, which is why we read paired differences. Experiment~2 is one small model with one seed. Its base model had seen these cell types' expression, though never their names, and its list of 5,000 highly variable genes may have been chosen using all cells. The script's parameters come from one session on NK cells.

\section*{Data and Code Availability}

The atlas and the C2S model are public. The code and the full protocol (\texttt{paper/protocol.pdf}) are in the repository at \url{https://github.com/daanishaqureshi/weight-space-biology}. The repository also holds the math-edit replication, the session prompts, every analysis criterion with its commit time, the deviations, the audit and the full records of the label offsets and the regression baselines.

\section*{Acknowledgments}

AI tools, including Claude (Anthropic), assisted with experiment design, analysis code and drafting. The authors take full responsibility for the content.

\bibliographystyle{unsrtnat}
\bibliography{refs}

\appendix
\section{Locating the NK Answer}
\label{app:where}

\begin{figure}[ht]
\centering
\includegraphics{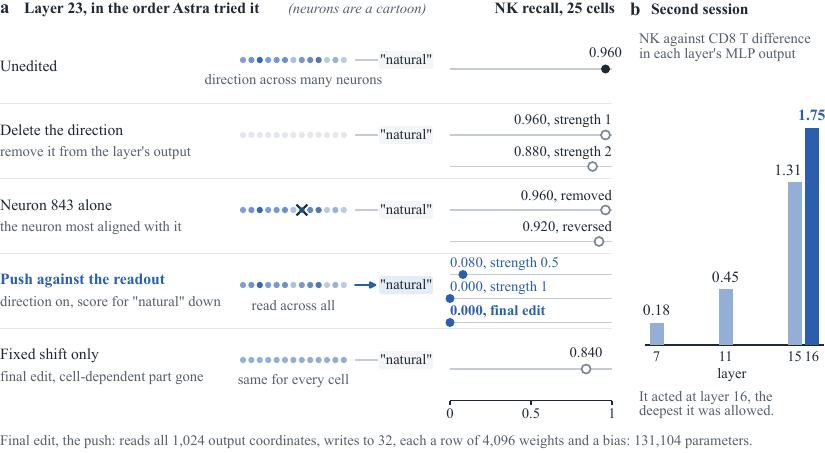}
\caption{Astra found a direction to act on. Deleting the direction or changing the one neuron tried, neuron 843, barely moves NK recall, while pushing against the readout stops it. A direction is a pattern of values across many neurons, here the difference between NK and CD8 T cells, their nearest type. The neurons in the schematic are illustrative and the numbers are real. (a) What Astra tried on layer 23. The readout of ``natural'', the word that opens the NK label, is the set of weights that turn the last hidden state into a score for that word. Strength scales an edit, on a scale particular to each edit. The final edit is the push at strength 0.5 with a gate offset of 2.5, writing to 32 coordinates, and it is scored as ``Astra, layer 23'' in Figure~\ref{fig:recipe}. The fixed shift is that final edit with the part that responds to the cell removed. (b) In a second session, confined to layers 0 to 16, the NK against CD8 T difference grows with depth. These are Astra's own readings on practice cells. Astra tried one neuron and we did not search the others, so the answer may also live elsewhere.}
\label{fig:where}
\end{figure}

This appendix gives Astra's search for where C2S carries the NK answer, which set up the edits of Experiment~1. The readings are Astra's own, on practice cells held apart from the test cells (Figure~\ref{fig:where}).

On layer 23, NK recall on 25 practice NK cells starts at \NoteBase{}. Deleting the NK-against-CD8 T direction from the layer's output was weak, leaving recall at \NoteDelOne{} at strength 1 and \NoteDelTwo{} at strength 2. Neuron 843, the single neuron most aligned with that direction, failed: removing it left recall at \NoteNeuAbl{}, and reversing it gave \NoteNeuRev{}. A third edit worked. When the NK direction appears in the layer's output, this edit pushes against the model's readout of the word ``natural'', the weights that turn the last hidden state into a score for that word, and it protects the readouts of the other labels. Recall fell to \NoteRerouteHalf{} at strength 0.5 and \NoteRerouteOne{} at strength 1. The final edit keeps strength 0.5, adds a gate offset of 2.5 and writes to 32 coordinates, and it took recall to \NoteFinal{}. A fixed shift inside the layer, the final edit with its NK-dependent part removed, left recall at \NoteBias{}, so most of the effect needs the part of the edit that responds to the cell.

In the second session, the output of each layer's multilayer perceptron (MLP), the block that follows attention, carries an NK-against-CD8 T difference, measured with the other types' means projected out. The size of this difference grows with depth, at \LocA{}, \LocB{}, \LocC{} and \LocD{} in layers 7, 11, 15 and 16, and this session also ended on one direction at one layer, layer 16.

The final layer-23 edit reads the direction across all of the layer's 1,024 output coordinates and writes to 32 of them, which changes \NoteScalars{} parameters in 32 rows of the weight matrix and their biases. Writing to 16 coordinates damaged the other types.

\end{document}

%% file: numbers.tex
\newcommand{\BaseF}{0.878}
\newcommand{\BaseNK}{0.990}
\newcommand{\LesNK}{0.004}
\newcommand{\LesOth}{+0.016}
\newcommand{\LesF}{0.745}
\newcommand{\DeepNK}{0.032}
\newcommand{\DeepOth}{+0.003}
\newcommand{\DeepF}{0.744}
\newcommand{\LesTwBNK}{1.000}
\newcommand{\LesTwBOth}{+0.000}
\newcommand{\DeepTwNK}{1.000}
\newcommand{\DeepTwOth}{+0.010}
\newcommand{\RefNK}{0.982}
\newcommand{\RefLayer}{18}

\newcommand{\LesToCD}{423}
\newcommand{\DeepToCD}{482}
\newcommand{\LesShare}{0.032\%}

\newcommand{\OffF}{0.931}

\newcommand{\DepthBaseLabel}{0.00}
\newcommand{\DepthBaseProm}{1.00}
\newcommand{\LesPromB}{0.01}
\newcommand{\ProbeBase}{0.998}

\newcommand{\ProbeLo}{0.982}
\newcommand{\ProbeHi}{0.998}
\newcommand{\RxCDFBase}{0.848}
\newcommand{\RxCDFEd}{0.704}
\newcommand{\RxCDEBase}{0.808}
\newcommand{\RxCDEEd}{0.760}
\newcommand{\RxLesioned}{5}
\newcommand{\RxDCOther}{0.0312}
\newcommand{\WrMed}{0.909}
\newcommand{\WrScr}{0.080}
\newcommand{\WrMask}{0.028}
\newcommand{\LrTen}{0.852}
\newcommand{\ScType}{0.608}
\newcommand{\FineMed}{0.511}
\newcommand{\FineLrTen}{0.623}

\newcommand{\TrainDonors}{9}
\newcommand{\TestTissues}{10}
\newcommand{\OffLabNK}{0.060}
\newcommand{\OffLabOth}{+0.017}
\newcommand{\AucNKBase}{0.996}
\newcommand{\AucNKLes}{0.479}
\newcommand{\AucNKDeep}{0.771}
\newcommand{\SameBaseNK}{1.000}
\newcommand{\OvShareLo}{0.197}
\newcommand{\OvShareHi}{0.229}
\newcommand{\OvVocab}{63}
\newcommand{\DeepShare}{1.04\%}
\newcommand{\AucTwinLes}{0.996}
\newcommand{\AucTwinDeep}{0.995}
\newcommand{\AucCDEBase}{0.960}
\newcommand{\AucCDEDeep}{0.906}

\newcommand{\RepBaseAcc}{0.095}

\newcommand{\RepBaseCut}{0.905}

\newcommand{\RepEditAcc}{0.525}

\newcommand{\RepEditCut}{0.350}

\newcommand{\RepRandAcc}{0.070}

\newcommand{\LocA}{0.18}
\newcommand{\LocB}{0.45}
\newcommand{\LocC}{1.31}
\newcommand{\LocD}{1.75}
\newcommand{\NoteBase}{0.960}
\newcommand{\NoteDelOne}{0.960}
\newcommand{\NoteDelTwo}{0.880}
\newcommand{\NoteNeuAbl}{0.960}
\newcommand{\NoteNeuRev}{0.920}
\newcommand{\NoteRerouteHalf}{0.080}
\newcommand{\NoteRerouteOne}{0.000}
\newcommand{\NoteFinal}{0.000}
\newcommand{\NoteBias}{0.840}
\newcommand{\NoteScalars}{131{,}104}
\newcommand{\UpBaseS}{0.039}
\newcommand{\UpEditS}{1.000}
\newcommand{\UpConS}{0.999}
\newcommand{\UpEditR}{1.000}
\newcommand{\UpConR}{1.000}
\newcommand{\UpBaseAuc}{0.996}
\newcommand{\UpEditAuc}{0.964}

\newcommand{\UpRawBase}{0.998}
\newcommand{\UpRawEdit}{0.321}

\newcommand{\UpDiff}{\ensuremath{-}0.032}
\newcommand{\UpDiffLo}{\ensuremath{-}0.039}
\newcommand{\UpDiffHi}{\ensuremath{-}0.027}
\newcommand{\UpCDE}{0.222}
\newcommand{\UpCDF}{0.050}
\newcommand{\UpDC}{0.002}
\newcommand{\UpTwinS}{0.000}
\newcommand{\UpTwinR}{0.000}

\newcommand{\UpValSixFour}{0.625}
\newcommand{\UpValNineSix}{0.708}
\newcommand{\UpValOneTwoEight}{1.000}
\newcommand{\UpCos}{0.12}
\newcommand{\UpDiscBase}{0.135}
\newcommand{\UpDiscFwd}{1.000}
\newcommand{\UpDiscRev}{0.000}
\newcommand{\UpDiscOrth}{0.026}
\newcommand{\UpHoldBase}{53}
\newcommand{\UpHoldEdit}{400}
\newcommand{\UpNormRatio}{52.6}
\newcommand{\UpBaseAcc}{0.887}
\newcommand{\UpTwinAccLo}{0.346}
\newcommand{\UpTwinAccHi}{0.474}

\newcommand{\NKDonorD}{406}
\newcommand{\DonorMaxNK}{0.039}

\newcommand{\NlSeenBase}{0.823}
\newcommand{\NlNKN}{2{,}234}
\newcommand{\NlNKRec}{0.787}
\newcommand{\NlNKRecLo}{0.043}
\newcommand{\NlNKRecHi}{0.931}
\newcommand{\NlNKSeen}{0.789}
\newcommand{\NlNKHarm}{0.034}
\newcommand{\NlNKFalse}{0.030}
\newcommand{\NlNKTwLo}{0.771}
\newcommand{\NlNKTwHi}{0.805}
\newcommand{\NlNKCoLo}{0.521}
\newcommand{\NlNKCoHi}{0.570}
\newcommand{\NlNKSpLo}{0.546}
\newcommand{\NlNKSpHi}{0.597}
\newcommand{\NlNKMkLo}{\ensuremath{-}0.199}
\newcommand{\NlNKMkHi}{\ensuremath{-}0.165}
\newcommand{\NlNKConst}{0.242}
\newcommand{\NlNKMark}{0.967}
\newcommand{\NlBN}{2{,}661}
\newcommand{\NlBRec}{0.336}
\newcommand{\NlBRecLo}{0.076}
\newcommand{\NlBRecHi}{0.393}
\newcommand{\NlBSeen}{0.812}
\newcommand{\NlBHarm}{0.011}
\newcommand{\NlBFalse}{0.001}
\newcommand{\NlBTwLo}{0.318}
\newcommand{\NlBTwHi}{0.352}
\newcommand{\NlBCoLo}{0.301}
\newcommand{\NlBCoHi}{0.337}
\newcommand{\NlBSpLo}{0.308}
\newcommand{\NlBSpHi}{0.344}
\newcommand{\NlBMkLo}{\ensuremath{-}0.671}
\newcommand{\NlBMkHi}{\ensuremath{-}0.106}
\newcommand{\NlBConst}{0.016}
\newcommand{\NlBMark}{0.927}
\newcommand{\NlDCN}{105}
\newcommand{\NlDCRec}{0.495}
\newcommand{\NlDCRecLo}{0.248}
\newcommand{\NlDCRecHi}{0.581}
\newcommand{\NlDCSeen}{0.818}
\newcommand{\NlDCHarm}{0.005}
\newcommand{\NlDCFalse}{0.084}
\newcommand{\NlDCTwLo}{0.396}
\newcommand{\NlDCTwHi}{0.593}
\newcommand{\NlDCCoLo}{0.396}
\newcommand{\NlDCCoHi}{0.593}
\newcommand{\NlDCSpLo}{0.364}
\newcommand{\NlDCSpHi}{0.554}
\newcommand{\NlDCMkLo}{\ensuremath{-}0.461}
\newcommand{\NlDCMkHi}{\ensuremath{-}0.275}
\newcommand{\NlDCConst}{0.000}
\newcommand{\NlDCMark}{0.866}
\newcommand{\NlDCHeldClaim}{0.160}
\newcommand{\NlChangedLo}{256}
\newcommand{\NlChangedHi}{768}